\documentclass[twocolumn]{article}
\usepackage[utf8]{inputenc}
\usepackage[a4paper, total={17cm, 25cm}]{geometry}
\usepackage{graphicx}
\usepackage{amsmath}
\usepackage{multirow}
\usepackage{xcolor}
\usepackage{pythonhighlight}
\usepackage[hidelinks]{hyperref}
\usepackage{caption}
\usepackage{subcaption}
\usepackage{enumerate}

\usepackage{tikzit}
\usetikzlibrary{backgrounds}
\pgfsetlayers{nodelayer, edgelayer}
\tikzstyle{DashedTextBox}=[fill=white, draw=black, shape=rectangle, dashed, text width=2cm, align=center, font={\footnotesize}, inner ysep=5pt]
\tikzstyle{DashedBackground}=[shape=rectangle, dashed, draw={rgb,255: red,255; green,154; blue,86}, line width=1.5pt, rounded corners]
\tikzstyle{Background}=[fill={rgb,255: red,106; green,211; blue,190}, draw=none, shape=rectangle, rounded corners]
\tikzstyle{TextBox}=[fill=white, draw=black, shape=rectangle, text width=2cm, align=center, font={\footnotesize}, inner ysep=5pt]
\tikzstyle{Diamond}=[fill={rgb,255: red,106; green,211; blue,190}, draw=none, shape=diamond]
\tikzstyle{data}=[-, draw={rgb,255: red,43; green,43; blue,43}, thick]
\tikzstyle{data_arrow}=[->, draw={rgb,255: red,43; green,43; blue,43}, thick]
\tikzstyle{divider}=[-, draw={rgb,255: red,128; green,128; blue,128}, ultra thick]
\tikzstyle{extra_arrow}=[draw={rgb,100: red,43; green,43; blue,43}, thick, ->]

\usepackage[capitalize]{cleveref}
\crefname{figure}{Fig.}{Figs.}
\crefname{table}{Table}{Tables}

\newcommand{\ket}[1]{\lvert {#1} \rangle}

\title{\vspace{-3ex}\textbf{
	Fault-Tolerant Compilation of Guppy Programs
}}
\author{
	\parbox{\linewidth}{\centering
		Pablo~Andres-Martinez,
		Henry~Semenenko,
		Maximilian~R\"usch,
		Callum~Macpherson,
		Alec~Edgington,
		Douglas~Wilson,
		Seyon~Sivarajah
	}
}
\date{ 
	\emph{Quantinuum, United Kingdom}
}

\begin{document}

\twocolumn[
  \begin{@twocolumnfalse}
    \maketitle
    \begin{abstract}
		We present Guppy FT, an open-source framework for fault-tolerant compilation of quantum programs written in Guppy.
		With Guppy FT, users with no QEC background can automatically encode their programs using quantum error correction (QEC) architectures that are independently developed by experts.
        QEC architecture developers enjoy all the expressivity Guppy provides to implement their gadgets, being able to create their own data structures and program arbitrary classical logic alongside their quantum gates.
        Guppy FT leverages the real-time capabilities of the Quantinuum software stack, enabling developers to program real-time criteria for the management of the QEC architecture's resources. We demonstrate the use of Guppy FT to automatically encode an application-inspired benchmark, and report results from running it on the Quantinuum Helios-1 quantum computer. 
		The experiment uses a Steane code architecture that supports automated QEC cycle insertion and parallel preparation of resource states; both features are shown to contribute to error suppression.
    \end{abstract}
	\vspace{3ex}
  \end{@twocolumnfalse}
]

\section{Introduction}

Guppy~\cite{Guppy} is a quantum programming language that supports arbitrary classical computation in real time alongside quantum computation, including measurement-dependent control flow.
Users may define functions and data structures on qubits and on classical data, and manage them using a Python-like syntax, with a linear type system that provides safety guarantees at compile time.

Recent QEC experiments on the Quantinuum Helios-1 quantum computer~\cite{Helios} have been implemented in Guppy~\cite{XY, HelixExperiment, ColorCodeExperiment, QUOPS}, demonstrating the language's practicality in the transition to the fault-tolerant era.
So far, these experiments have been developed by QEC experts who implemented their own Guppy libraries for their choice of QEC code.
In this paper, we present Guppy FT, a framework that enables users with no QEC background to encode and run arbitrary Guppy programs.
Users of Guppy FT choose to encode their program using a target QEC architecture from a collection of architectures independently developed by experts.

\begin{figure}[!t]
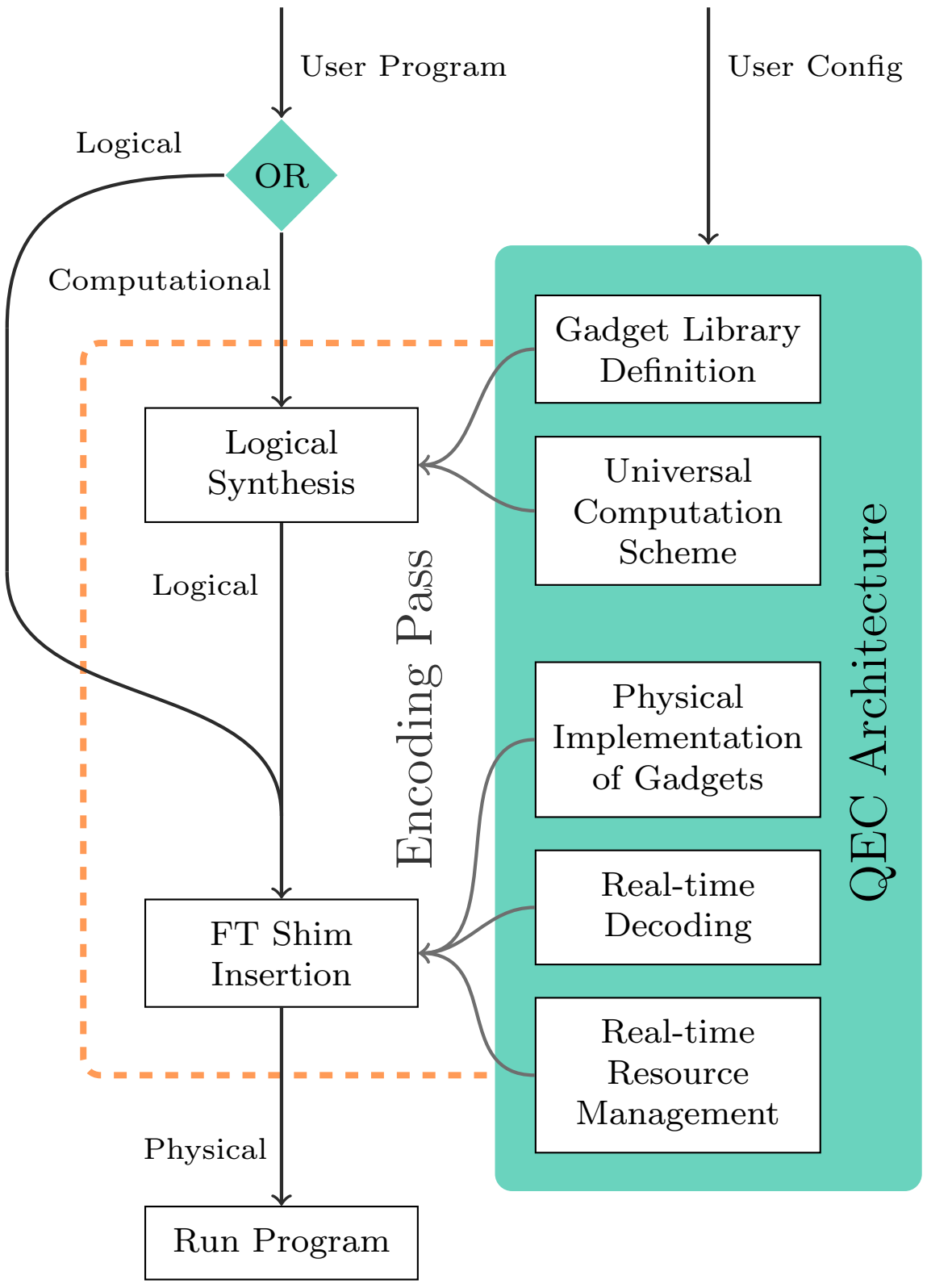

	\ctikzfig{figures/workflow}
	\caption{Steps of the automated encoding pass provided by Guppy FT. 
    Each QEC architecture must provide the means to implement these steps: it must specify how to perform universal quantum computation, how to decode, and how to manage its resources.} 
	\label{fig:workflow}
\end{figure}
\begin{figure*}[t]
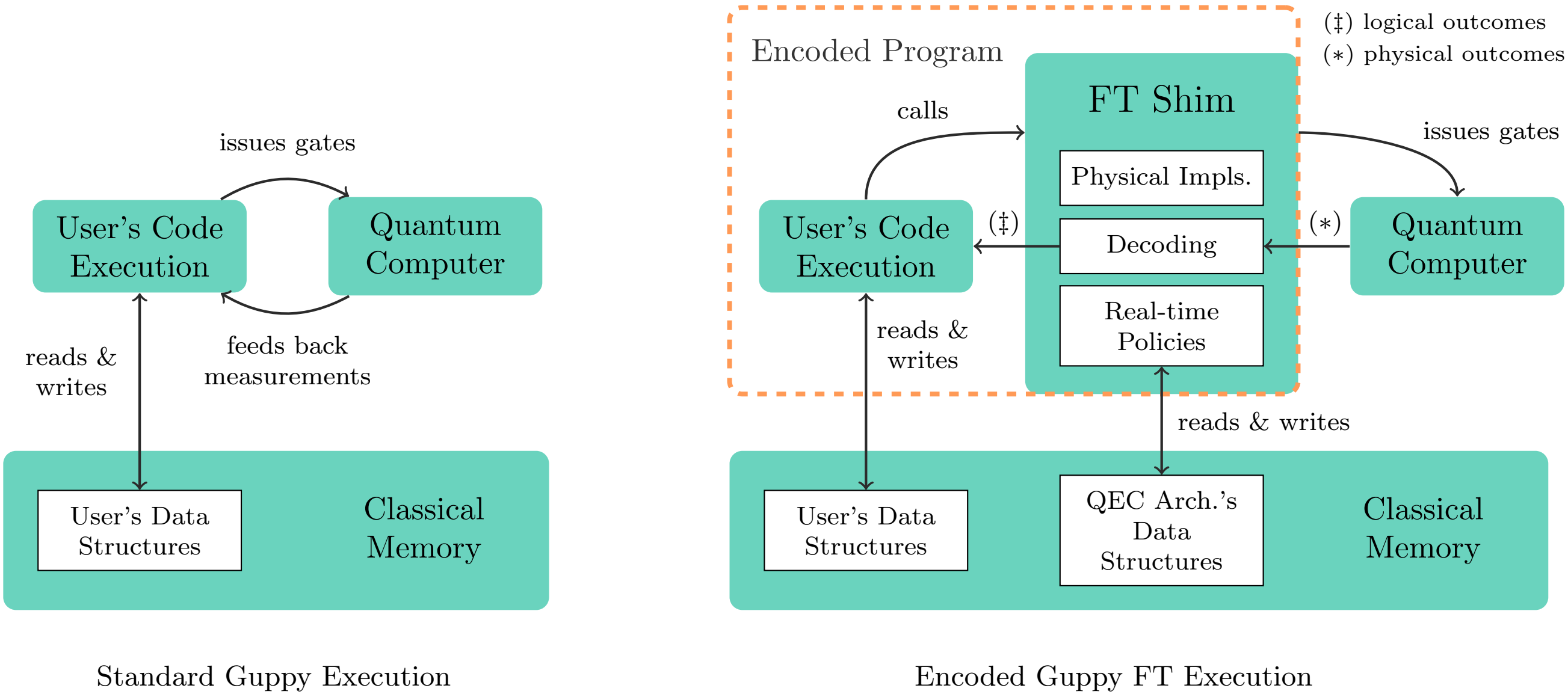

	\centering
	\begin{subfigure}[b]{0.35\textwidth}
		\centering
		\ctikzfig{figures/realtime_std}
		\caption*{Standard Guppy Execution}
		\label{fig:standard_guppy}
	\end{subfigure}
	\hfill
	\begin{subfigure}[b]{0.5\textwidth}
		\centering
		\ctikzfig{figures/realtime_encoded}
		\caption*{Encoded Guppy FT Execution}
		\label{fig:encoded_guppy}
	\end{subfigure}
	\hspace{0.025\textwidth}
	\caption{Comparison of the real-time execution of a standard Guppy program and a Guppy program that has been encoded with Guppy FT. The encoded program includes an `FT shim' that handles the execution of the logical gadgets and tracks the real-time information necessary for decoding, QEC cycle insertion, and resource state management.}
	\label{fig:realtime}
\end{figure*}

We make a distinction between three levels of abstraction: (1) the computational level, where the quantum computer is assumed to be noiseless and support an arbitrary gate set; (2) the logical level, where programs are written in terms of the gadgets supported by the QEC architecture; and (3) the physical level, where logical code blocks and gadgets are implemented on physical qubits and the device's gate set.
Standard examples of `gadgets' in a QEC architecture are logical gates, logical state preparation protocols and syndrome extraction circuits, and their defining characteristic is that they act on code blocks and preserve the QEC code's stabilizer group.\footnote{A `code block' is the smallest logical quantum register that a QEC code provides. According to the standard $[[n,k,d]]$ notation for QEC codes, a code block uses $n$ physical qubits to provide $k$ logical qubits. The code distance $d$ determines the level of error suppression the code can achieve (larger $d$ is better). A `stabilizer' is a global property the $n$ physical qubits of a code block must satisfy for it to be valid. Measuring the stabilizers of a code block is what allows us to gather evidence of which errors occur during program execution. For an introduction to QEC, we recommend~\cite{QECtutorial}.}

\cref{fig:workflow} illustrates the steps to automatically encode a Guppy program using a selected QEC architecture.
The QEC architecture specifies the library of gadgets that logical programs may use, the scheme to realize universal quantum computation by combining these gadgets, and the implementation of the gadgets themselves.
Users of Guppy FT may choose to write their program at the computational level, relying on the framework to automatically encode it, or they may use the architecture's gadget library to write their program directly at the logical level. 
Users may also adjust certain aspects of the QEC architecture to their program, using configuration parameters that the architecture developer exposes.

The encoding pass acts on a HUGR~\cite{HUGR}, an intermediate representation of programs used by Quantinuum's stack.
Users write their programs in Guppy~\cite{Guppy}, which are then compiled to HUGR before applying the encoding pass on them.\footnote{Other programming languages may be supported, given a suitable compiler to HUGR is provided.}
Additional program transformations may be applied before the encoding pass, such as $T$-count optimization passes offered by Quantinuum's TKET~\cite{TKET}. QEC architecture developers may also provide bespoke optimization passes to be run during the encoding pass itself.

The first step of the encoding pass, logical synthesis, receives a computational-level program and transforms it into an equivalent program that exclusively uses the gadgets provided by the QEC architecture.
The architecture developer is responsible for specifying this program transformation, describing how universal computation is realized in the QEC architecture.
Common universal computation schemes include partially fault-tolerant architectures~\cite{Iceberg}, injection-based architectures~\cite{JPMC}, and architectures based on code surgery~\cite{code_surgery}. 
As Guppy FT evolves, program transformation passes for standard schemes will be provided. 

The logical-level program, either produced by the logical synthesis step or written directly by the user, is transformed into a physical program by inserting an `FT shim'.
The FT shim provides the physical implementation of each gadget and handles the real-time management of the data structures and resources of the QEC architecture, as illustrated in \cref{fig:realtime}.
The implementation of logical gadgets is not limited to a deterministic sequence of physical quantum gates; it may involve adaptive circuits~\cite{CSD}, real-time decoding, automatic QEC cycle insertion, and arbitrary classical logic for real-time resource management; see \cref{sec:features}.

\section{Usage}
\label{sec:usage}

Guppy FT can be installed from PyPI,\footnote{\url{https://pypi.org/project/guppyft/}} and its source is available on GitHub~\cite{FTrepo}.
Additional closed-source proprietary QEC architectures are available via the Nexus Console~\cite{Nexus}---Quantinuum's cloud service.

The architectures we offer at the time of writing are:
\begin{itemize}
    \item \textit{Open-source Steane architecture}. All gadgets are implemented fault-tolerantly. The architecture supports Steane-style (section 13.2.2 from Ref.~\cite{QECtutorial}), Knill-style (section 13.2.3 from Ref.~\cite{QECtutorial}) and the self-flagged syndrome extraction method of Reichardt~\cite{Reichardt}. It includes parallel state factories and automated QEC cycle insertion. Decoding is performed via code-capacity look-up tables, both during QEC cycles and magic state injection.
	\item \textit{Open-source `ToyK2' architecture}. This is a pedagogical example on how to deal with $[[n,k,d]]$ QEC codes where $k>1$. Specifically, it uses a $[[4,2,2]]$ code where both $S$ and $T$ gates are realized via resource state injection. The state preparation gadgets are not fault tolerant. As the name suggests, the architecture is not expected to perform well; instead, its goal is to showcase real-time qubit assignment to code blocks. This is a quantum error \textit{detection} (QED) architecture; shots are early-exited when an error is detected, instead of being corrected.
    \item \textit{Proprietary Iceberg architecture}. The architecture supports the family of $[[k\!+\!2, k, 2]]$ Iceberg codes, for any even code block size $k \geq 2$ chosen by the user. Users can submit computational programs to the Nexus Console~\cite{Nexus} to be automatically encoded; logical programs are also supported. This is a QED architecture, with error detection mechanisms and early-exit on logical measurements and QED cycles. Computation is realized via partially fault-tolerant rotations, using gadgets optimized for execution on Quantinuum's devices.
\end{itemize}

In addition to Quantinuum-provided QEC architectures, external users may contribute their own architectures to Guppy FT. Our documentation~\cite{FTdocs} includes a guide on the process, and the open-source examples in our repository~\cite{FTrepo} will continue to be updated to illustrate how new features of the framework are used.

\cref{code:usage} demonstrates the use of Guppy FT to automatically encode a computational program with the open-source Steane architecture.\footnote{The syntax and capabilities described in this section correspond to the package version \texttt{guppyft==0.7.0} and may be updated in future releases. For up-to-date information, see the package's documentation~\cite{FTdocs}.}
The user creates a new instance of the Steane architecture via the \texttt{SteaneBuilder}, configuring it with the desired parameters.
Then, the \texttt{encode} method of the Steane architecture instance is called on the compiled HUGR, producing an encoded program that is ready for submission to the Quantinuum software stack.

In the case of a logical program, the user's Guppy program should only use the quantum operations provided by the \texttt{guppyft.code.steane.logical} module, and the same steps from \cref{code:usage} apply, with the difference that the method \texttt{implement\_ops} of the architecture is called instead of \texttt{encode}.
In the case of closed-source architectures, the user calls the architecture's \texttt{annotate} method instead of \texttt{encode}.
With \texttt{annotate}, the user decorates their HUGR with metadata on how the program should be encoded, and the encoding is then carried out server-side when the program is submitted to the Nexus Console.

\begin{figure}[t]
\begin{lstlisting}[style=mypython]
# Write a program in Guppy
@guppy
def main() -> None:
	...
	
# Compile the program to HUGR
program = main.compile()

# Define a QEC policy
qec_policy = QECPolicy(
	style=QECStyle.Steane, 
	threshold=15,
)
qec_policy.costs.inject_t = 1.0
qec_policy.costs.cx = 1.0

# Configure state preparation factories
zero_factory = RUSStateFactoryConf(
	size=5, max_attempts=3)
magic_factory = RUSStateFactoryConf(
	size=2, max_attempts=3)

# Configure the Steane architecture
steane_arch = (
  SteaneBuilder
  .new(n_blocks=12)
  .with_qec_policy(qec_policy)
  .with_zero_factory_conf(zero_factory)
  .with_magic_factory_conf(magic_factory)
  .build()
)

# Encode the program
encoded_program = steane_arch.encode(program)

\end{lstlisting}
\caption{Example of the code a user writes to configure a Guppy FT architecture (open-source Steane) and use it to automatically encode a Guppy program.}
\label{code:usage}
\end{figure}

\section{Features}
\label{sec:features}

As illustrated previously in \cref{fig:realtime}, Guppy FT introduces an FT shim into the user's program that handles the interaction with the quantum computer.
The FT shim may manage additional data structures in classical memory; these are used by the features we describe in this section to track real-time information, using it to decide which gates are issued to the quantum computer.

\subsection{QEC cycle insertion}

A QEC cycle---or QEC round---is a gadget whose sole purpose is to perform error correction; in a noiseless setting, it acts as the identity on the logical qubits.
It is comprised of two components: a syndrome extraction circuit, which measures the stabilizers of the code, and the classical computation required to decide which correction to apply, known as `decoding'.
In principle, we would like to apply QEC cycles as frequently as possible, so that errors are corrected before they spread.
However, each QEC cycle introduces additional quantum gates into the program, which slows down progress and may cause other code blocks to idle, accumulating more errors.
In the current early fault-tolerance regime, the frequency at which QEC cycles should be inserted is determined by a program-dependent trade-off.
Consequently, Guppy FT offers its users the ability to configure this frequency via the QEC insertion policies:
\begin{lstlisting}[style=mypython]
qec_policy = QECPolicy(
	style=QECStyle.Steane, 
	threshold=15,
)
qec_policy.costs.inject_t = 1.0
qec_policy.costs.cx = 1.0
\end{lstlisting}

An internal real-time variable tracks the accumulated cost per code block, starting at $0$ and increasing whenever a logical gadget is applied, by an amount given by the cost provided by the user.
When a code block's accumulated cost reaches the \texttt{threshold}, a QEC cycle is automatically inserted and the value of the real-time variable is reset to $0$.
More nuanced real-time policies can be defined, offering different configuration options to the user.

The same configuration options apply to error detection architectures, such as the Iceberg architecture.
The key difference is that quantum error detection (QED) cycles discard the shot when an error is detected, so the frequency of QED cycle insertion must be tuned to strike a balance between a reasonable discard rate and a satisfactory level of error suppression.

\subsection{State factories}
\label{sec:state_factories}

Every QEC architecture must specify how it initializes its logical qubits---often in the $\ket{0}$ logical state---and how to prepare any additional logical resource states it may require for its universal computation scheme---for instance, $T\ket{+}$.
The QEC literature often proposes repeat-until-success strategies for state preparation~\cite{GotoRUS, JPMC}, where the state preparation gadget includes a compact error detection circuit, and the whole gadget is repeated until no error is detected.

State preparation is the bottleneck of many QEC architectures, and repeat-until-success strategies imply it is not possible to deterministically predict when logical states will be available.
Guppy FT provides state factories for real-time management of state preparation.
We define a state factory as the subroutine in the encoded program responsible for preparing a particular kind of logical state  (e.g.\ $\ket{0}$ and $T\ket{+}$).
A single state factory may have multiple parallel `assembly lines' that attempt to prepare several copies of the resource state simultaneously.
Users can configure the parameters of the factories producing the resource states for the QEC architectures:
\begin{lstlisting}[style=mypython]
state_factory = RUSStateFactoryConf(
	size=2, 
	max_attempts=3,
)
\end{lstlisting}
The factory's \texttt{size} determines the number of states that are prepared in parallel, whereas \texttt{max\_attempts} acts as a cutoff on the repeat-until-success loop, so that the framework automatically discards shots where an excessive number of attempts would cause the data code blocks to idle for too long.

\begin{figure}
\begin{lstlisting}[style=mypython, showtabs=true]
@guppy
def get_state(self) -> LogicalBlock[n]:
	
	for _ in range(self.max_attempts):
		
		# If empty, request a new batch
		if len(self.batch) == 0:
			for _ in range(self.size):
				self.batch.push(
					self.prep_routine()
				)
		
		# Check if an attempt succeeded
		pre_block = self.batch.pop()
		state = pre_block.force_check()
		
		# If successful, return it
		if state.is_some():
			return state.unwrap()
		else:
			state.unwrap_nothing()
	exit("Ran out of attempts!")
\end{lstlisting}
\caption{Simplified Guppy implementation of \texttt{get\_state} from \texttt{StateFactory}.}
\label{code:state_factory}
\end{figure}

\cref{code:state_factory} provides a simplified implementation of our current open-source state factory policy.
To illustrate the real-time behaviour of \cref{code:state_factory}, we walk through the execution of a single call to \texttt{get\_state}, configured with \texttt{size=2} and \texttt{max\_attempts=3}, assuming success occurs on the third attempt.
\begin{enumerate}
	\item On the first attempt, the \texttt{batch} queue is empty, so the loop over \texttt{range(self.size)} issues the preparation of as many states as the factory's \texttt{size}. Then, we pop the first element from \texttt{batch} and check the outcomes of the flag measurements, which indicate if the preparation succeeded. Since the program counter steps through the Guppy program sequentially, the execution is blocked until the quantum computer has returned the measurement outcomes. Note, however, that the previous loop has issued all quantum operations to prepare two states (\texttt{size=2}) so, if sufficient qubits and gate zones are available, both are executed in parallel while we wait for the measurement outcomes.
	Under our assumption, the first preparation attempt fails, the invalid state is discarded, and we proceed to the next attempt.
	\item On the second attempt, the \texttt{batch} is not empty, and we immediately check if the second of the state preparations issued in the previous iteration succeeded.
	Provided the two preparation subroutines ran in parallel, the state is ready to be inspected.
	Once again, we assume preparation failed and move on to the final attempt.
	\item On the third attempt, the \texttt{batch} is empty, so two state preparation gadgets are issued. This time, preparation succeeds, and the logical state is returned by \texttt{get\_state} to the user program. Any surplus state is kept in the \texttt{batch} and used on the next call to \texttt{get\_state}. In the event of a third failure, we would have depleted all \texttt{max\_attempts} and the shot would have been discarded.
\end{enumerate}
Our implementation of \texttt{StateFactory} is the same for the preparation of both $\ket{0}$ and $T\ket{+}$ logical states in the Steane architecture, as well as the all-$\ket{0}$ logical state of the Iceberg architecture. They are specialized at initialization of the architecture, when the \texttt{StateFactory} object is given the \texttt{prep\_routine} Guppy function that prepares the desired state. 

\subsection{Parameterized code families}

Architectures can support parameterized families of codes.
Our Iceberg architecture supports the family of $[[k+2,k,2]]$ Iceberg codes parameterized by an even positive integer \texttt{k}.\footnote{The requirement that \texttt{k} is even comes from the definition of the Iceberg code family and is imposed by every Guppy function that prepares a code block.}
A code block is represented by a generic \texttt{Iceberg[k]} Guppy data structure, where the value of \texttt{k} must be specified at compile time.
The gadgets are implemented generically over \texttt{k}, as illustrated in the case of \texttt{cx\_all} in \cref{code:iceberg}.

\begin{figure}
\begin{lstlisting}[style=mypython]
@guppy.struct
class Iceberg[k: nat]:
  top: qubit
  bottom: qubit
  bulk: array[qubit, k]

@guppy
def cx_all[k: nat](
  ctrl: Iceberg[k], tgt: Iceberg[k]
) -> None:
  cx(ctrl.top, tgt.top)
  cx(ctrl.bottom, tgt.bottom)
  for i in range(k):
    cx(ctrl.bulk[i], tgt.bulk[i])
\end{lstlisting}
\caption{A fragment of the Guppy library for the parameterized Iceberg $[[k\!+\!2, k, 2]]$ architecture.}
\label{code:iceberg}
\end{figure}

The value of $k$ is a mandatory argument that the user provides when instantiating a new Iceberg architecture via the \texttt{IcebergBuilder}, alongside the maximum number of code blocks the encoded program may use, in a similar way to \cref{code:usage}.
At the time of writing, all code blocks used within a single program must share the same value of $k$.
Note that, in the signature of \texttt{cx\_all}, both the control and target blocks are parameterized by the same Guppy variable \texttt{k}, so Guppy's type system will enforce that both blocks have the same size.
The same code block parameterization approach can be used to define a QEC architecture for colour codes or surface codes parameterized by the code distance $d$.

\subsection{Assignment of qubits to logical blocks}

There are promising QEC codes where each code block contains more than one logical qubit, such as qLDPC codes~\cite{qLDPC} with high encoding rate, as well as the Iceberg code~\cite{Iceberg}.
For automatic encoding of computational programs, we have two options: static assignment and real-time assignment.

For programs involving control flow, it may not be feasible to assign all qubits to blocks statically. The most efficient assignment of qubits within the body of a function generally depends on the context in which it is called, which may vary between calls.
Furthermore, the number of qubits that need to be allocated at any particular point can be undecidable at compile time.

We consider two approaches to address this problem. First, we can remove some of the control flow by inlining functions and unrolling loops, improving opportunities for static assignment while increasing the size of the program.
Secondly, for qubits that are not assigned at compile time, we create a special `dynamic qubit' type, which is assigned to a block during program execution, once all relevant control-flow decisions have been resolved.

\subsubsection{Static assignment}

The task of the logical synthesis step from \cref{fig:workflow} is to transform the user's computational program to a semantically equivalent program that uses the logical gadgets of the architecture. This involves two decision streams: rebasing the computational operations to the logical gadgets and assigning computational qubits to code blocks. In general, these may be intertwined, but for QEC codes that are sufficiently expressive, such as the Iceberg code, it is a useful simplification to perform them sequentially.

When encoding with the Iceberg architecture, we start by replacing all qubits with dynamic qubits, and then use a greedy algorithm to assign them to code blocks within regions with no control flow. This placement is only performed in dataflow regions with no qubit inputs or outputs, i.e.~those that allocate and free all qubits within the region.

The procedure is:
\begin{enumerate}
\item Rebase quantum operations to a gate set supported by the Iceberg architecture.
\item Replace all qubit types with dynamic qubits.
\item Within each dataflow region satisfying the requirement specified above:
\begin{enumerate}[(i)]
    \item Group qubits into blocks in allocation order.
    \item Trace the qubits and their assignments through the DAG, replacing the rebased operations acting on dynamic qubits with Iceberg gadgets acting on code blocks.
\end{enumerate}
\end{enumerate}
All purely classical operations are left untouched.

\subsubsection{Real-time assignment}

Any `dynamic qubits' that remain after static assignment are handled at runtime by the following real-time assignment procedure, which is illustrated in the open-source `ToyK2' architecture and generalized for our proprietary Iceberg architecture.

We instantiate a stack of available $kM$ logical qubits to be managed by the `FT shim' (see \cref{fig:realtime}), where $M$ is an upper bound on the number of logical code blocks the user wishes to use.
Each logical qubit is identified by a tuple of integers $(\textit{block}, \textit{address})$ where $\textit{block} < M$ and $\textit{address} < k$.
Whenever the user program requests the preparation of a logical qubit, we pop one element from the stack and assign the program's qubit to that address. If the corresponding code block is not already live, it is prepared in the $\ket{0}^{\otimes k}$ logical state; otherwise, the corresponding logical qubit is ready to be used.
When the user program requests a qubit is measured and freed, we non-destructively measure the corresponding logical $\overline{Z}$ operator with an ancilla qubit, report the outcome, and push the address of the logical qubit into the stack, indicating it is available for reuse.\footnote{In the Iceberg architecture, the gadget for such a non-destructive $\overline{Z}$ measurement repeats the measurement of the corresponding physical Pauli operator twice, checking that both outcomes agree before reporting the result, so that the gadget is fault tolerant to measurement errors up to the code's distance, $d=2$.}
If all qubits of a particular block have been freed, we release the whole block, making its physical qubits available for reuse.

The physical implementation of a logical gadget depends on the addresses of the qubits it acts on.
When using real-time assignment, the QEC architecture must specify a real-time strategy to choose the appropriate physical implementation to call; this can be realized with an if-statement that inspects the $(\textit{block}, \textit{address})$ tuple of the logical qubit.

\subsection{Validation of Clifford gadgets}
Guppy FT includes a testing framework that validates the physical implementation of a Clifford gadget against its intended logical semantics in the noiseless regime.
The developer provides a \texttt{StabilizerCode} definition, where they specify the stabilizer generators and logical operators of the QEC code. 
For each gadget, the developer provides Guppy functions for both its physical implementation and its intended action on logical qubits.
As an example, in \cref{code:validation} we specify that a logical $S$ gate is implemented on the Steane code by applying an $S^\dagger$ gate on each of the seven physical qubits.
Validation is performed by calling the \texttt{valid\_clifford\_implementation} function, which returns \texttt{True} if and only if the physical implementation preserves the code stabilizers and performs the specified logical action.

\begin{figure}
\begin{lstlisting}[style=mypython]
# Provide a Steane code definition
STEANE_DEF =
  StabilizerCode.from_python_strings(
    ...  # Specify [[n,k,d]]
    generators=[
      "XXXXIII", "IXXIXXI", "IIXXIXX",
      "ZZZZIII", "IZZIZZI", "IIZZIZZ",
    ],
    x_logicals=["XXXXXXX"],
    z_logicals=["ZZZZZZZ"],
)

# Specify S on an array of k=1 qubits
@guppy
def spec_s(block: array[qubit, 1]) -> None:
  s(block[0])

# Implement logical S on an n=7 qubit array
@guppy
def impl_s(block: array[qubit, 7]) -> None:
  for i in range(len(block)):
    sdg(block[i])

# Perform the validation check
assert valid_clifford_implementation(
  spec_s,
  impl_s,
  STEANE_DEF,
)
\end{lstlisting}
\caption{Example of validation of a logical $S$ gate on the Steane code.}
\label{code:validation}
\end{figure}

The validation check is single-shot and is performed via comparison of stabilizer tableaux.
Given a physical implementation $U_P$ of a gadget with logical action $\overline{U}$, the check automatically generates a Guppy program producing the state $(I \otimes U_P) \ket{\overline{\Phi}}$, where $\ket{\overline{\Phi}}$ is a bundle of logical Bell states.
We simulate a single noiseless shot of the program on Selene---Quantinuum's emulator framework---using Stim~\cite{Stim} as its backend, and obtain the resulting stabilizer tableau.
The implementation $U_P$ is correct if and only if the resulting $2n$-qubit tableau represents the Pauli subgroup containing the $2(n\!-\!k)$ Pauli strings $\mathcal{S} \otimes I$ and $I \otimes \mathcal{S}$ for all code stabilizers $\mathcal{S}$ as well as the $2k$ Pauli strings describing the intended logical action of the gate: $\sigma \otimes \overline{U}\sigma \overline{U}^\dagger$ for every $\sigma \in \{\overline{X}_i, \overline{Z}_i \mid 0 \leq i < k\}$.
These $k$-qubit logical Pauli strings are translated to $n$-qubit physical Pauli strings using the definition of the logical operators from the \texttt{StabilizerCode}.
The check is performed in $O(n^2)$ Pauli string multiplications using a procedure similar to Gaussian elimination.

Guppy FT also provides validation of gadgets for the preparation of logical stabilizer states.
The approach is simpler than in the case of logical gates: a state preparation function has no input qubits, so it can readily be simulated in Selene to obtain its stabilizer tableau.
We simply need to check that the resulting $n$-qubit tableau represents the Pauli subgroup containing the $n\!-\!k$ code stabilizer generators and the $k$ logical Pauli operators that stabilize the target logical state. 

Our validation framework supports gadgets that use ancilla qubits and measurements, as long as the Guppy function deterministically implements a Clifford unitary (or pure stabilizer state) in the absence of noise.
Any stabilizer code is supported, including $k>1$ and non-CSS codes.
The gadgets being validated can act on multiple code blocks of the same QEC code.

\section{Case study}
\label{sec:case_study}

\begin{figure*}[t]
\centering
\includegraphics[width=\textwidth]{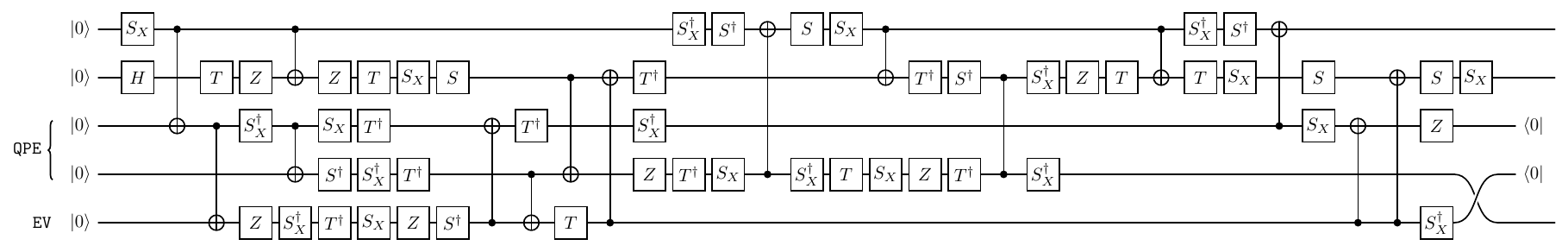}
\caption{Reproduction of figure 18 from Ref.~\cite{JPMC} with two minor changes: we do not postselect on the \texttt{EV} qubit and the second data qubit starts on the $\ket{0}$ state, followed by $H$ and $T$ gates, rather than preparing it directly in the $T\ket{+}$ state. The circuit uses $5$ qubits, $14$ $T$ gates, and $15$ two-qubit gates. Our mirrored experiment applies this circuit followed by its adjoint, where the postselection of the QPE ancilla qubits corresponds to initialization of the qubits in the $\ket{0}$ state at the start of the adjoint circuit.}
\label{fig:hhl_circuit}
\end{figure*}

In Ref.~\cite{JPMC}, the authors demonstrated the fault-tolerant execution of two Steane-encoded quantum algorithms, QAOA and HHL, on the Quantinuum Helios-1 quantum computer.
We draw inspiration from their instance of the HHL algorithm as a case study for our encoding pass, and report results from running it on the Quantinuum Helios-1 quantum computer.

Our experiment is a mirrored benchmark of the optimized HHL circuit from Ref.~\cite{JPMC}. Specifically, we write a Guppy program for the circuit in \cref{fig:hhl_circuit} and follow it with its adjoint. A shot is marked as a success if the program recovers the initial all-zero state at the end of the computation. We perform randomized compilation at the logical level to satisfy the noise tailoring assumptions of mirrored benchmarking~\cite{LogicalRC}.
We use mirrored benchmarking to circumvent the need for state tomography, reducing the number of shots we need to perform, while making the outcomes more straightforward to interpret for logical error rate benchmarking.

\subsection{Algorithmic error detection}
\label{sec:early_exit}

Of the five qubits in the original HHL program (\cref{fig:hhl_circuit}), two are ancilla qubits for QPE, which are guaranteed to return to $\ket{0}$ at the end of the circuit.
This guarantee was used in the original work~\cite{JPMC} as an algorithmic error-detection mechanism.
In our mirrored benchmark, this error-detection mechanism now occurs at the mid-point of program execution, when the forward evolution completes. 
If either of these mid-circuit measurements return a non-zero outcome, the shot is exited early and discarded, not counting towards the logical error rate.
We do not perform further postselection on these qubits at the end of the program: if any of the five qubits are not returned to $\ket{0}$ we interpret it as a logical error.

\subsection{QEC architecture settings}
\label{sec:settings}

The QEC architecture we use in this case study is an enhanced version of the open-source Steane architecture from \cref{sec:usage}, differing from it in the following aspects:
\begin{itemize}
	\item The implementation of the Steane code gadgets follows Ref.~\cite{JPMC}, including the novel magic state preparation gadget from figure 3(b) of Ref.~\cite{JPMC}.
	\item The implementation of the logical gadgets includes randomized compiling, as described in Ref.~\cite{LogicalRC}, using Guppy's real-time randomness generation independently for each shot.
	\item The policy for QEC cycle insertion is global, rather than managed on a per-code-block basis. Namely, we track the total number of logical gates applied, regardless of the code block, and apply QEC cycles on all of the program's qubits simultaneously when the threshold is reached.
\end{itemize}
This proprietary Steane architecture will be available on the Nexus Console~\cite{Nexus} in the coming months.
The latter two changes will be opt-in, since there are program-dependent trade-offs to consider.

In our case study, we use two different configurations for the real-time QEC cycle insertion policy:
\begin{itemize}
	\item \emph{Deactivated}. The cost of each operation is set to $0.0$ along with $\texttt{threshold}>0$, so QEC cycles are never inserted into the program.
	\item \emph{Every 15 multi-block gadgets}. The costs of the logical gadgets for $T$ and $T^\dagger$ injection, as well as $CX$ and $CZ$ are set to $1.0$, and the threshold is set to $15$. The QEC cycles use the teleportation-based Steane-style syndrome extraction circuit from Ref.~\cite{JPMC}.
\end{itemize}
The latter setting matches the frequency of QEC cycle insertion that achieved the best performance from the original experiment in Ref.~\cite{JPMC}, with the difference that QEC cycles are issued on all five logical qubits simultaneously.
This global policy implies we apply corrections on qubits that would otherwise spend a long time idling, due to the heterogeneity of the circuit's structure.
In concrete terms, the first policy corresponds to $0$ QEC cycles being performed, and the second policy corresponds to a total of $15$ QEC cycles: three rounds on all five code blocks.

After encoding with the Steane architecture, the HHL circuit requires a minimum of $47$ physical qubits.\footnote{Concretely, $35$ physical qubits to encode the $5$ computational qubits and $12$ more physical qubits to be reused for fault-tolerant state preparation of each $T\ket{+}$ state ($7$ for the code block, and $5$ for ancilla qubit flags).}
Since the Quantinuum Helios device has $98$ physical qubits~\cite{Helios}, we can use the remaining physical qubits for parallel state preparation.
We consider two settings for our real-time state factory policy:
\begin{itemize}
	\item \emph{Serial}. Sets \texttt{size=1} for both $\ket{0}$ and $T\ket{+}$ factories. Consequently, all state preparation is performed sequentially, matching the approach from the original experiment.
	\item \emph{Parallel}. Sets \texttt{size=5} for the $\ket{0}$ factory, and \texttt{size=2} for the $T\ket{+}$ factory. These values were chosen by trial and error on emulation of the program, with the goal of minimizing logical error rate. 
\end{itemize}
For both settings, we used \texttt{max\_attempts=3}.
Parallel state preparation significantly reduces shot time, as shown in \cref{tab:settings}.

\subsection{Results}

\begin{figure*}[!t]
	\centering
	\includegraphics[scale=0.41]{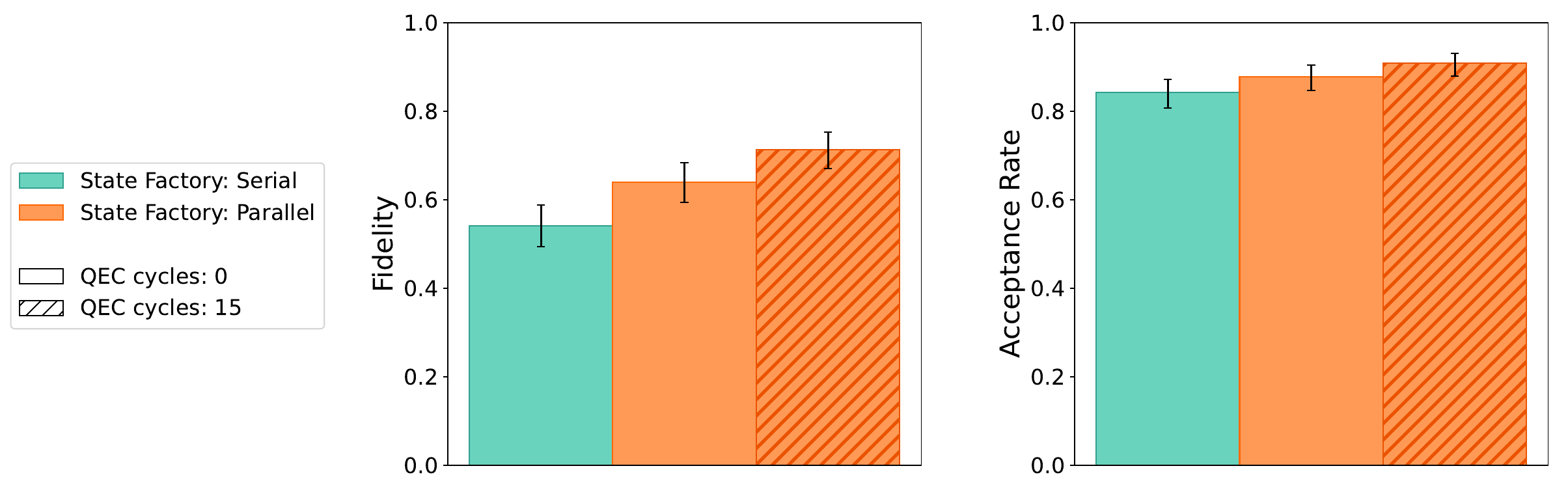}
	\caption{Results from running the Steane-encoded mirrored HHL experiment on the Quantinuum Helios-1 quantum computer. We provide data for three different combinations of the state factory and QEC cycle settings from \cref{tab:settings}. We ran $500$ shots for each combination; the error bars denote $2\sigma$ Wilson confidence intervals ($95\%$).
	The fidelity is the proportion of the completed shots that return the correct result.
	The acceptance rate is the proportion of shots that complete.
	Among all of the shots that did not complete, only a single one was due to exceeding the \texttt{max\_attempts=3} limit of state preparation; all others were discarded by the algorithmic error-detection mechanism
	described in \cref{sec:early_exit}.}
	\label{fig:results}
\end{figure*}
\begin{figure*}[th]
	\centering
	\includegraphics[scale=0.53]{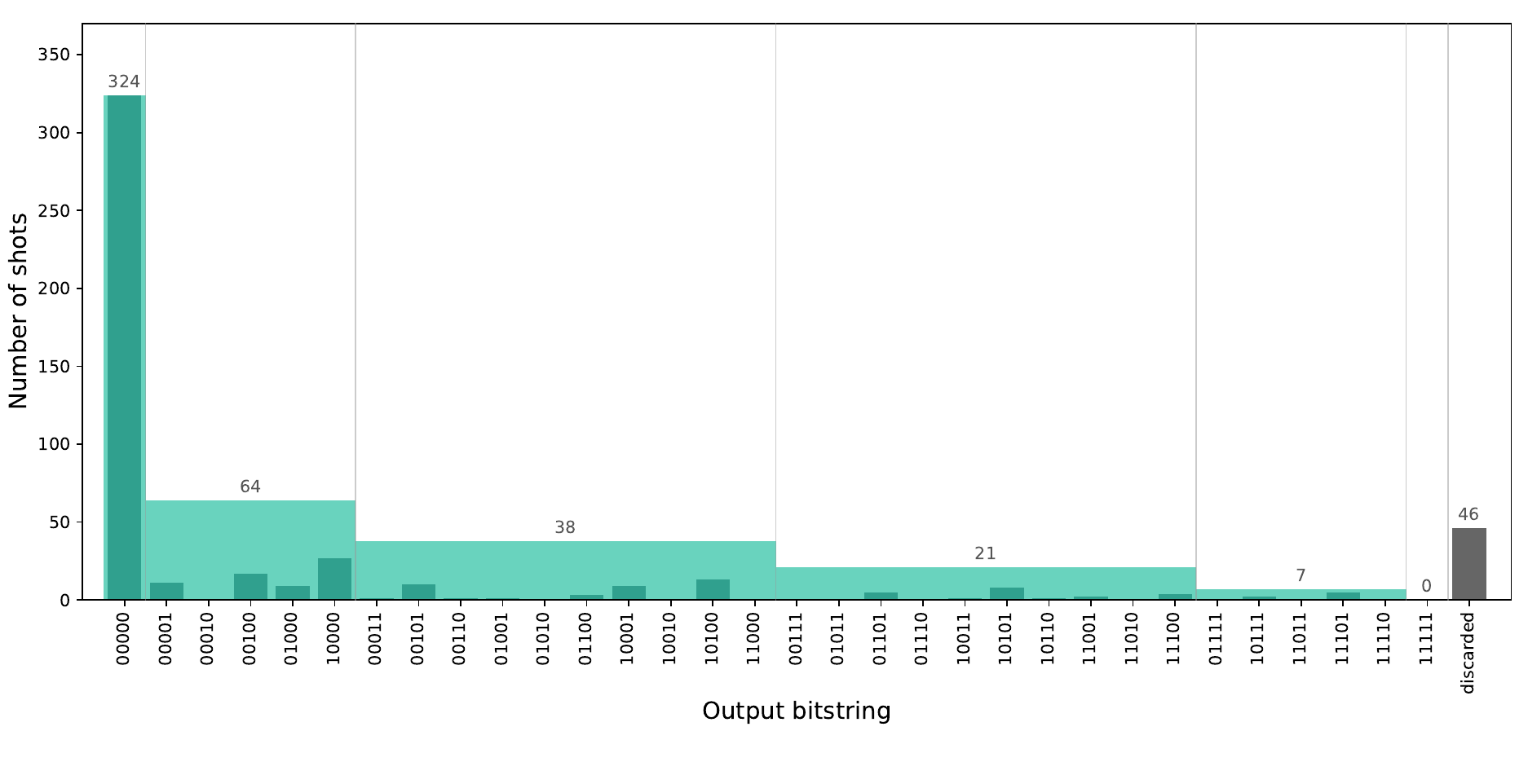}
	\caption{Histogram of the outcomes of $500$ shots for the best performing setting: parallel state preparation and 15 QEC cycles. The shot is successful if the outcome is the all-zero bitstring. Bitstrings are grouped by their Hamming weight.}
	\label{fig:outcomes}
\end{figure*}

\cref{fig:results} reports results from running the Steane-encoded mirrored HHL experiment on the Quantinuum Helios-1 quantum computer.
The results show that both parallelization of state preparation and insertion of QEC cycles improve the performance of the program on the quantum computer.
The original experiment~\cite{JPMC} already showed that QEC cycle insertion does reduce the logical error rate of this program on the Quantinuum Helios-1 quantum computer.
Our results provide evidence that parallelization of state preparation independently improves performance, and that it combines favourably with QEC cycle insertion.
This is expected: parallelization reduces shot time, as shown in \cref{tab:settings}, which reduces the impact of memory errors.

\begin{table}[!b]
	\caption{Settings for the QEC architecture used in our case study, along with their shot time overheads, including all ion transport and cooling. Shot time overheads are given as percentages w.r.t.~the same baseline. Shot times assume all state preparations succeed on the first attempt.}
	\centering
	\vspace{2ex}
	\small
	\def\arraystretch{1.2}
	\begin{tabular}{|c|c|c|}
		\hline
		\multirow{2}{5em}{\centering State factory} & \multirow{2}{5em}{\centering QEC cycles} & \multirow{2}{5em}{\centering Shot time overhead} \\
		& & \\
		\hline
		Serial & Deactivated & Baseline \\
		Serial  & Every 15 multi-block ops & +54\% \\
		Parallel  & Deactivated & -24\% \\
		Parallel  & Every 15 multi-block ops & +7\% \\
		\hline
	\end{tabular}
	\label{tab:settings}
\end{table}

The benefit of parallelizing state preparation varies depending on the program and the choice of QEC code.
Shot time is decreased by increasing gate zone utilization, but for large code blocks or programs that are already highly parallel, the gate throughput may already be at its limit.
Moreover, unlike in serial on-demand preparation, our parallel state factories may be preparing states before they are required, potentially accumulating errors due to idling.

Since our experiment is closely related to the original HHL experiment from Ref.~\cite{JPMC}, we expect that parallel state preparation would boost the performance of their application as well.
In table V from Ref.~\cite{JPMC}, the record fidelity of their Steane-encoded experiment on the Quantinuum Helios-1 quantum computer is $0.966$. This is achieved with a setting of \texttt{max\_attempts=1} for state preparation, which causes roughly half of the shots to be discarded.
In the case where they use the same \texttt{max\_attempts=3} as we do, their reported fidelity is $0.827$.
Still, we cannot make a direct comparison with their results, since our experiment is twice as long due to mirroring.
A simple approximation is to assume that a success of the mirrored experiment would require two consecutive successes of the original experiment; thus, our point of comparison would be $0.827^2 \approx 0.684$.\footnote{
Such an approximation disregards the effect of coherent errors cancelling out between the forward and backward executions in the mirrored experiment, but we have prevented such cancellation in our experiment by using standard randomized compiling techniques~\cite{LogicalRC}, as discussed in \cref{sec:settings}.}
This value is below our best fidelity from \cref{fig:results}, $0.714^{+0.040}_{-0.043}$, but within its $95\%$ confidence interval.
Our acceptance rate, $0.908^{+0.022}_{-0.029}$, is considerably higher than that of the original experiment in the matching \texttt{max\_attempts=3} regime, $(415+194) / 1000 = 0.609$.\footnote{To calculate the acceptance rate from Ref.~\cite{JPMC}, we add up the number of shots they report as passing the \texttt{QEC=0} algorithmic error detection check discussed in \cref{sec:early_exit}. Thus, we are aggregating together both branches of the \texttt{EV} qubit outcome, since the postselection they apply on this qubit is not for the sake of error detection, and we do not postselect on it in our mirrored experiment.}
The significant improvement in acceptance rate is likely due to two key factors: (i) incremental improvements to the Quantinuum Helios-1 device and (ii) the additional QEC cycles our policy inserts on the qubits that are used for algorithmic error-detection (\cref{sec:early_exit}).

\cref{fig:outcomes} shows the distribution of outcomes from Quantinuum Helios-1 for the best performing configuration of the Steane-encoded mirrored HHL experiment.
The vast majority of the shots successfully return the all-zero bitstring.
Bitstrings with Hamming weight one are the second most frequent bin, corresponding to logical errors that affect a single code block; larger Hamming weights have monotonically decreasing frequency.

\section{Outlook}
\label{sec:conclusions}

We have presented Guppy FT, a framework that enables Guppy users with no QEC training to take advantage of QEC architectures developed by experts.
The current release of Guppy FT supports encoding with the Steane code and the Iceberg code, and includes features such as automated QEC cycle insertion, parallel state preparation and automated assignment of qubits to code blocks of multiple logical qubits ($k > 1$).
The framework integrates seamlessly with the Quantinuum software stack, as illustrated by our end-to-end experiment run on the Quantinuum Helios-1 quantum computer.
Our experiment demonstrates a regime where both parallel state preparation and QEC cycle insertion improve performance on a Steane-encoded application-inspired benchmark.

The QEC architectures currently provided in Guppy FT defer the selection of good configuration parameters to the user, who should use emulation to fine-tune the parameters to their program.
This provides maximum flexibility, but it also implies additional work for users who wish to treat QEC encoding as a black box.
Ideally, we would provide default values that are sensible for most programs, or offer tools to automatically analyze a program and set these values.
In the case of QEC cycle insertion, recent work~\cite{QUOPS} has shown that applying QEC cycles frequently enough to guarantee full-program fault tolerance in the Steane architecture is practical on the Quantinuum Helios-1 quantum computer.
As quantum computers continue to grow in size while maintaining physical error rates sufficiently low, the overhead of QEC cycle insertion will become less prominent, and inserting QEC cycles after every non-transversal gate will become the norm.
For architectures that discard shots upon error detection, such as the Iceberg architecture, the trade-off will always remain program dependent, and further research is required to optimize the frequency of QED cycle insertion.

The parallelization of state preparation currently offered in Guppy FT could be further improved if it became more dynamic, adapting to the demand from the user program and the physical resources available on the quantum computer.
This motivates the development of a `logical scheduler' component that monitors the real-time execution of the encoded program and plans ahead to reduce bottlenecks.
Our `FT shim' is a primitive version of a logical scheduler written in Guppy, which can be refined further as needed to improve performance of QEC architectures.
Some features will require further co-design with the rest of the software stack, such as thread-level parallelization of state factories and monitoring of idling time on code blocks to influence QEC cycle insertion.

The QEC architectures we currently support use simple decoders that can be succinctly described in look-up tables, included in the Guppy implementation of the gadgets.
However, for higher distance codes and syndrome extraction schemes that require correlated decoding, it is infeasible to enumerate the appropriate reaction to every possible syndrome readout.
Instead, the literature offers heuristic decoders that attempt to infer the optimal correction at runtime.
Generally, these decoders will not be written in Guppy, but may be called within Guppy programs by appropriate linking of compiled libraries.
In future versions of Guppy FT, QEC architecture developers will be able to annotate their gadgets with detectors and observables, as well as manage the decoding window via a dedicated real-time policy.

The Guppy FT framework is open source. 
We encourage QEC experts to develop their own architectures and we welcome contributions to the repository~\cite{FTrepo}.
QEC architectures developed by Quantinuum will use this open source framework, which will continue to evolve as needed to support new features.
QEC architectures that are optimized for Quantinuum devices will remain closed source and will be available to users via the Nexus Console~\cite{Nexus} cloud service.
The next addition to Nexus Console will be the enhanced Steane architecture we have used for our case study and, after that, our next goal is to include other 2D colour codes with higher distance~\cite{ColorCodeExperiment}, as well as the $\text{C}_4$-Helix [[20,2,6]] architecture from Ref.~\cite{HelixExperiment}.

\section*{Acknowledgements}

We acknowledge the outstanding work from all of our colleagues at Quantinuum whose work has enabled the development of Guppy FT and its operation on Helios. 
We are especially grateful to colleagues who have contributed gadgets and feedback on the QEC architectures currently supported in Guppy FT.
We thank David Amaro, Silas Dilkes, and Walden Killick for helpful discussion and feedback on the manuscript.
We thank Kenny Campbell for his internship at Quantinuum, whose work shaped the first version of the QEC cycle insertion policy.

\bibliography{refs}

\end{document}